\documentclass[11pt]{article}
\usepackage[margin=1in]{geometry}
\usepackage{amsmath,amssymb,amsthm}
\usepackage[T1]{fontenc}
\usepackage{lmodern}
\usepackage{microtype}
\usepackage{booktabs}
\usepackage{graphicx}
\usepackage{placeins}

\newtheorem{theorem}{Theorem}
\newtheorem{proposition}{Proposition}
\newtheorem{lemma}{Lemma}
\newtheorem{corollary}{Corollary}
\theoremstyle{definition}
\newtheorem{assumption}{Assumption}
\newtheorem{example}{Example}
\theoremstyle{remark}
\newtheorem{remark}{Remark}

\newcommand{\R}{\mathbb{R}}
\newcommand{\Z}{\mathbb{Z}}
\newcommand{\ws}{\omega_s}
\newcommand{\wN}{\omega_N}
\newcommand{\eps}{\varepsilon}

\title{Band-Edge Aliasing and Whittle Estimation}
\author{Terence D. Agbeyegbe\thanks{Department of Economics, Hunter College and the
Graduate Center, The City University of New York. Email: tagbeyeg@hunter.cuny.edu.}}
\date{August 2026}

\begin{document}
\maketitle

\begin{abstract}
\noindent When a continuous-time stationary process is observed at equally spaced
times, the spectral density of the observations is the sum of translates of the
continuous-time spectral density, and the translates other than the central one
constitute the aliasing error. This paper studies the size of that error at a fixed
sampling interval. For spectral densities that are convex beyond the Nyquist
frequency, the aliasing error is shown to be nondecreasing in absolute frequency
across the band. The worst error on any sub-band is therefore attained at its upper
edge, and at the Nyquist frequency it equals an explicit half-integer lattice sum.
The same argument gives the exact worst-case error from retaining finitely many
translates, and explicit bounds under a power-law envelope. These results are used to
evaluate the misspecification of Whittle contrasts that ignore or truncate aliasing.
For spectral densities with a power-law tail, the relative misspecification of the
uncorrected contrast at the Nyquist frequency exceeds one and depends, in the limit,
only on the tail exponent and not on the sampling interval. In simulations with
Mat\'ern processes the resulting asymptotic bias in the decay parameter ranges from
7 to 50 percent, and it is removed by a number of translates that can be chosen from
the tail exponent.

\medskip
\noindent\textit{Keywords:} aliasing; continuous-time processes; discrete sampling;
spectral density; Whittle estimation; Mat\'ern model; Hurwitz zeta function.
\end{abstract}

\section{Introduction}

Let $X(t)$ be a weakly stationary continuous-time process with spectral density $S$,
observed at the times $nT$ for a sampling interval $T>0$. With $\ws=2\pi/T$, the
spectral density of the sampled sequence is, up to normalization, the folded sum
\[
S_d(\omega)=\sum_{k\in\mathbb{Z}}S(\omega+k\ws),\qquad |\omega|\le\wN=\pi/T,
\]
and the difference $\eps(\omega)=S_d(\omega)-S(\omega)$, contributed by the translates
$k\neq0$, is the aliasing error. Unless $S$ vanishes outside the band, the sampled
data carry information about $S_d$ and not about $S$. This is the source of the
identification problem for continuous-time models estimated from discrete data
studied by Phillips (1973) and Hansen and Sargent (1983), and it is a source of bias
whenever a continuous-time spectral density is fitted to a periodogram without
correction. The question addressed here is quantitative: for a given $S$ and a given
$T$, how large is $\eps$, where in the band is it largest, and how many translates
must be retained for the folded sum to be computed to a stated accuracy?

Existing results answer parts of this question. The most precise are asymptotic.
Brockwell, Ferrazzano and Kl\"uppelberg (2012) obtain first-order expressions, as
$T\to0$, for the spectral density of a sampled continuous-time autoregressive moving
average process, and Brockwell, Ferrazzano and Kl\"uppelberg (2013, Theorem~5) extend
them to spectral densities that are regularly varying at infinity with index
$-\alpha$, $\alpha>1$: the sampled spectral density is asymptotically proportional to
a sum of $|\omega|^{-\alpha}$ and two Hurwitz zeta terms, the latter being the
contribution of the aliases. Their purpose is to characterize the local second-order
behavior of the process and the innovation variance of the sampled sequence, and the
result holds in the limit. At a fixed sampling interval, Stein (1999, Section~3.8)
introduces the supremum over a frequency set of the ratio of the aliased part to the
whole of the folded spectrum, shows that it bounds the share of the prediction error
attributable to those frequencies, and bounds it for spectral densities lying between
two multiples of $(1+|\omega|)^{-\alpha}$. That bound is an envelope: it depends on
the ratio of the two multiples and is informative only for frequencies well inside
the band. The classical sampling-theory literature bounds a different object, the
error in reconstructing the signal, in terms of out-of-band power (Brown, 1978).

In the statistical literature aliasing is treated chiefly as a computational matter.
The debiased Whittle likelihood of Sykulski, Olhede, Guillaumin, Lilly and Early
(2019) accounts for it by working with the autocovariance sampled at the observation
times, and its spatial extension by Guillaumin, Sykulski, Olhede and Simons (2022)
reports comparisons in which the folded spectral density is approximated by a finite
number of translates. Guinness (2022) studies the folded Mat\'ern spectral density on
a grid in connection with approximations to the inverse covariance. These
contributions show that the correction matters in practice. They do not provide
explicit statements about the size of the error that is being corrected, or about the
error that remains when the folded sum is truncated.

This paper provides such statements at a fixed sampling interval, under a shape
condition on the tail of $S$. The condition is that $S$ be convex on
$[\wN,\infty)$; nothing is assumed about $S$ inside the band, and no parametric form
is imposed. The main result (Theorem~\ref{thm:main}) is that the aliasing error, and more
generally the remainder $r_K$ left after retaining the translates $|k|\le K$, is
nondecreasing in $|\omega|$ on the band. Three consequences follow. The worst error
on any sub-band $[-\omega_0,\omega_0]$ is the value at $\omega_0$. At the Nyquist
frequency the error has the closed expression
$\eps(\wN)=\sum_{m\in\mathbb{Z}}S((m-\tfrac12)\ws)-S(\wN)$, with an analogous identity
for $r_K$, so that the worst-case error of a truncated folded sum is known exactly.
And when $S$ is nonincreasing inside the band, the supremum considered by Stein is
obtained in closed form (Corollary~\ref{cor:stein}) in place of an envelope; in particular the
aliased share of the folded spectrum at the Nyquist frequency is never less than one
half. Under a power-law envelope the truncation error is bounded by an explicit
multiple of a Hurwitz zeta function, which yields a rule for the number of translates
required. The proof of the theorem rests on an elementary property of convex
functions and does not use differentiability. As $T\to0$ the identities reduce to the
corresponding values of the asymptotic representation of Brockwell, Ferrazzano and
Kl\"uppelberg (2013); the leading constants are therefore theirs, and what is added
is the exact statement at each fixed $T$ and the ordering across the band.

The second part of the paper draws out the implications for Whittle estimation of
continuous-time models. The score of a Whittle contrast that ignores or truncates
aliasing, evaluated at the true parameter, is a weighted integral of the ratio
$\delta_K$ of the neglected translates to the retained ones (Proposition~\ref{prop:score}), and the
results above give the supremum of this ratio exactly for the uncorrected contrast
and bound it for truncated contrasts (Proposition~\ref{prop:delta}). For a spectral density with
tail exponent $\alpha$, the supremum for the uncorrected contrast over the full band
converges as $T\to0$ to $2(1-2^{-\alpha})\zeta(\alpha)-1$, which exceeds one and
involves no other feature of the model (Corollary~\ref{cor:D}). Sampling more finely therefore
does not reduce the misspecification of the uncorrected contrast over the full band;
restricting the contrast to a fixed range of frequencies, or retaining a number of
translates determined by $\alpha$, does. A Monte Carlo study with Mat\'ern processes
is consistent with these conclusions. When the smoothness parameter is known, the
uncorrected estimator of the decay parameter has an asymptotic bias of 41 to 50 percent
for $\alpha=2$, 13 to 20 percent for $\alpha=3$ and 7 to 11 percent for
$\alpha=4$, and it remains of that order when the sampling interval is reduced by a
factor of four; when the smoothness is estimated, the aliased power is absorbed into
it, and a true value of $0.5$ is estimated as approximately $0.3$. Five translates on
each side reduce the bias in the decay parameter to at most 2 percent in every
configuration considered. Across estimators and configurations the asymptotic bias is
close to proportional to the supremum of $\delta_K$.

The scope of the results should be stated plainly. They concern scalar processes
observed at equally spaced times. The convexity condition holds for Mat\'ern spectral
densities at every sampling interval of practical interest and for rational spectral
densities once the Nyquist frequency lies beyond the last inflection point, but it
fails when a spectral peak lies above the Nyquist frequency, and an example shows
that the maximum of the aliasing error can then be interior. In that case only the
uniform bound of Proposition~\ref{prop:uniform}, which requires a monotone tail, remains available.
The bound for truncated Whittle contrasts is conservative by a factor of about two in
the cases examined, and no new estimator is proposed: the contribution is to the
understanding and control of an approximation that existing estimators already make.

The paper is organized as follows. Section~\ref{sec:setting} sets out the notation and the two tail
assumptions. Section~\ref{sec:uniform} gives the uniform bound under a monotone tail. Section~\ref{sec:main}
contains the monotonicity theorem and the exact identities. Section~\ref{sec:relative} treats relative
aliasing and its relation to Stein's bound, and Section~\ref{sec:trunc} the truncation of the folded
sum. Section~\ref{sec:asymp} relates the results to the asymptotic theory, and Section~\ref{sec:examples} gives the
Mat\'ern and rational examples. Section~\ref{sec:whittle} develops the implications for Whittle
estimation, Section~\ref{sec:mc} reports the Monte Carlo study, and Section~\ref{sec:conclusion} discusses
limitations and concludes.

\section{Setting and assumptions}\label{sec:setting}

Let $S:\R\to[0,\infty)$ be the spectral density of a real, zero-mean, weakly stationary
continuous-time process, so that $S$ is even and integrable. The process is observed at
times $nT$, $n\in\Z$, with sampling interval $T>0$. Write
\[
\ws=\frac{2\pi}{T},\qquad \wN=\frac{\ws}{2}=\frac{\pi}{T},
\]
for the sampling frequency and the Nyquist frequency in radians per unit time. The
spectral density of the sampled sequence, expressed on the band $[-\wN,\wN]$ and up to
the usual normalizing factor, is the folded sum
\begin{equation}\label{eq:Sd}
S_d(\omega)=\sum_{k\in\Z}S(\omega+k\ws),\qquad |\omega|\le\wN ,
\end{equation}
and the aliasing error is the part of \eqref{eq:Sd} contributed by the translates
$k\neq 0$,
\begin{equation}\label{eq:eps}
\eps(\omega)=S_d(\omega)-S(\omega)=\sum_{k\neq 0}S(\omega+k\ws),\qquad |\omega|\le\wN .
\end{equation}
For an integer $K\ge 0$ we also define the truncated alias sum and its remainder,
\begin{equation}\label{eq:trunc}
\eps_K(\omega)=\sum_{0<|k|\le K}S(\omega+k\ws),\qquad
r_K(\omega)=\eps(\omega)-\eps_K(\omega)=\sum_{|k|>K}S(\omega+k\ws),
\end{equation}
so that $r_0=\eps$. Two lattice sums at half-integer multiples of $\ws$ recur
throughout:
\begin{equation}\label{eq:PR}
P_{1/2}(\ws)=2\sum_{m\ge 1}S\bigl((m-\tfrac12)\ws\bigr),\qquad
R_K(\ws)=2\sum_{m> K}S\bigl((m-\tfrac12)\ws\bigr),
\end{equation}
with $R_0=P_{1/2}$. Since $S$ is even, $P_{1/2}(\ws)=\sum_{m\in\Z}S((m-\tfrac12)\ws)$.

\begin{assumption}[Monotone tail]\label{ass:mono}
$S$ is nonincreasing on $[\wN,\infty)$.
\end{assumption}

\begin{assumption}[Convex tail]\label{ass:convex}
$S$ is convex on $[\wN,\infty)$.
\end{assumption}

Both assumptions concern $S$ only at and beyond the Nyquist frequency, and both depend
on the sampling interval through $\wN$. Nothing is assumed about the shape of $S$
inside the band. The first lemma shows that Assumption~\ref{ass:convex} implies
Assumption~\ref{ass:mono}, so that the convex-tail results below require a single
hypothesis.

\begin{lemma}\label{lem:convmono}
Let $S\ge 0$ be integrable. If $S$ is convex on $[\wN,\infty)$, then $S$ is
nonincreasing on $[\wN,\infty)$ and $S(x)\to 0$ as $x\to\infty$.
\end{lemma}

\begin{proof}
Suppose $S(b)>S(a)$ for some $\wN\le a<b$. For $x>b$, convexity gives
\[
S(x)\ \ge\ S(b)+\frac{S(b)-S(a)}{b-a}\,(x-b),
\]
and the right-hand side tends to infinity with $x$, which contradicts the integrability
of $S$. Hence $S$ is nonincreasing on $[\wN,\infty)$. A nonnegative, nonincreasing,
integrable function on a half-line tends to zero.
\end{proof}

\begin{lemma}\label{lem:conv}
Under Assumption~\ref{ass:mono} the series \eqref{eq:Sd} and \eqref{eq:eps} converge
for every $|\omega|\le\wN$, the sums in \eqref{eq:PR} are finite, and
\begin{equation}\label{eq:intbound}
R_K(\ws)\ \le\ \frac{2}{\ws}\int_{(K-\frac12)\ws}^{\infty}S(x)\,dx\quad (K\ge 1),
\qquad
P_{1/2}(\ws)\ \le\ 2S(\wN)+\frac{2}{\ws}\int_{\wN}^{\infty}S(x)\,dx .
\end{equation}
\end{lemma}

\begin{proof}
For $m\ge 2$ the interval $[(m-\tfrac32)\ws,(m-\tfrac12)\ws]$ lies in $[\wN,\infty)$ and
$S$ is nonincreasing on it, so
$S((m-\tfrac12)\ws)\le \ws^{-1}\int_{(m-\frac32)\ws}^{(m-\frac12)\ws}S(x)\,dx$. Summing
over $m>K$ with $K\ge 1$ gives the first bound in \eqref{eq:intbound}; summing over
$m\ge 2$ and adding the term $m=1$, which equals $S(\wN)$, gives the second. Finiteness
of \eqref{eq:PR} follows. Convergence of \eqref{eq:Sd} and \eqref{eq:eps} follows from
the termwise bound \eqref{eq:termwise} established in the proof of
Proposition~\ref{prop:uniform}.
\end{proof}

\section{A uniform bound under a monotone tail}\label{sec:uniform}

\begin{proposition}[Uniform bounds]\label{prop:uniform}
Under Assumption~\ref{ass:mono}, for every $|\omega|\le\wN$ and every integer $K\ge 0$,
\begin{equation}\label{eq:uniform}
0\ \le\ r_K(\omega)\ \le\ R_K(\ws).
\end{equation}
In particular $0\le\eps(\omega)\le P_{1/2}(\ws)$ on the whole band.
\end{proposition}

\begin{proof}
Fix $|\omega|\le\wN$ and $k\neq 0$. Then
$|\omega+k\ws|\ge |k|\ws-\wN=(|k|-\tfrac12)\ws\ge\wN$. Since $S$ is even and
nonincreasing on $[\wN,\infty)$,
\begin{equation}\label{eq:termwise}
0\ \le\ S(\omega+k\ws)\ \le\ S\bigl((|k|-\tfrac12)\ws\bigr).
\end{equation}
Summing \eqref{eq:termwise} over $|k|>K$, each value $|k|=m>K$ occurs twice, which
gives \eqref{eq:uniform}. The case $K=0$ is the statement for $\eps$.
\end{proof}

\section{Monotonicity and exact identities under a convex tail}\label{sec:main}

The exact results rest on an elementary property of convex functions.

\begin{lemma}[Symmetric sums of a convex function]\label{lem:sym}
Let $\varphi$ be convex on an interval $I$, let $c\in I$, and let $0\le t<t'$ be such
that $c-t'$ and $c+t'$ lie in $I$. Then
\[
\varphi(c+t)+\varphi(c-t)\ \le\ \varphi(c+t')+\varphi(c-t').
\]
\end{lemma}

\begin{proof}
Put $\lambda=(t'+t)/(2t')\in[\tfrac12,1)$. Then
$c+t=\lambda(c+t')+(1-\lambda)(c-t')$ and
$c-t=(1-\lambda)(c+t')+\lambda(c-t')$. Convexity gives
\[
\varphi(c+t)\le\lambda\varphi(c+t')+(1-\lambda)\varphi(c-t'),\qquad
\varphi(c-t)\le(1-\lambda)\varphi(c+t')+\lambda(c-t'),
\]
and adding the two inequalities yields the claim.
\end{proof}

\begin{theorem}[Monotonicity of the aliasing error]\label{thm:main}
Let $S$ be an even, nonnegative, integrable function satisfying
Assumption~\ref{ass:convex}. Then, for every integer $K\ge 0$:
\begin{enumerate}
\item[(i)] the remainder $r_K$ is even and nondecreasing on $[0,\wN]$; in particular
the aliasing error $\eps=r_0$ is even and nondecreasing on $[0,\wN]$;
\item[(ii)] for every $\omega_0\in[0,\wN]$,
\begin{equation}\label{eq:subband}
\sup_{|\omega|\le\omega_0}r_K(\omega)=r_K(\omega_0),\qquad
\inf_{|\omega|\le\wN}r_K(\omega)=r_K(0)=2\sum_{m>K}S(m\ws);
\end{equation}
\item[(iii)] at the band edge,
\begin{equation}\label{eq:edgeK}
\sup_{|\omega|\le\wN}r_K(\omega)=r_K(\wN)=R_K(\ws)-S\bigl((K+\tfrac12)\ws\bigr).
\end{equation}
\end{enumerate}
For $K=0$, statement (iii) is the band-edge identity
\begin{equation}\label{eq:edge}
\sup_{|\omega|\le\wN}\eps(\omega)=\eps(\wN)=P_{1/2}(\ws)-S(\wN),
\end{equation}
and consequently $\eps(\wN)\ge S(\wN)$.
\end{theorem}

\begin{proof}
By Lemma~\ref{lem:convmono}, Assumption~\ref{ass:mono} holds, so all series converge by
Lemma~\ref{lem:conv}. Evenness of $r_K$ follows from evenness of $S$ on replacing $k$
by $-k$ in \eqref{eq:trunc}.

Pair the terms $k=m$ and $k=-m$ in \eqref{eq:trunc} and use $S(\omega-m\ws)=S(m\ws-\omega)$:
\begin{equation}\label{eq:pairs}
r_K(\omega)=\sum_{m>K}g_m(\omega),\qquad
g_m(\omega)=S(m\ws+\omega)+S(m\ws-\omega),\quad 0\le\omega\le\wN .
\end{equation}
For $m\ge 1$ and $0\le\omega\le\wN$ the two arguments $m\ws\pm\omega$ lie in
$[(m-\tfrac12)\ws,(m+\tfrac12)\ws]\subseteq[\wN,\infty)$, on which $S$ is convex.
Lemma~\ref{lem:sym}, applied with $\varphi=S$, $c=m\ws$, $t=\omega$ and $t'=\omega'$,
shows that $g_m(\omega)\le g_m(\omega')$ whenever $0\le\omega<\omega'\le\wN$. A
convergent sum of nondecreasing functions is nondecreasing, which proves (i). Statement
(ii) follows from (i), evenness, and $g_m(0)=2S(m\ws)$.

For (iii), evaluate \eqref{eq:pairs} at $\omega=\wN$:
\[
r_K(\wN)=\sum_{m>K}S\bigl((m+\tfrac12)\ws\bigr)+\sum_{m>K}S\bigl((m-\tfrac12)\ws\bigr).
\]
Shifting the index in the first sum gives
$\sum_{m>K}S((m+\tfrac12)\ws)=\sum_{m>K}S((m-\tfrac12)\ws)-S((K+\tfrac12)\ws)$, and
\eqref{eq:edgeK} follows from the definition of $R_K$ in \eqref{eq:PR}. Finally, for
$K=0$ the term $m=1$ of $P_{1/2}(\ws)$ equals $2S(\wN)$, so
$\eps(\wN)=P_{1/2}(\ws)-S(\wN)\ge S(\wN)$.
\end{proof}

\begin{remark}[What the theorem does and does not use]\label{rem:scope}
The proof uses evenness, integrability and convexity of $S$ on $[\wN,\infty)$. It does
not use differentiability, rationality, a power-law tail, or any property of $S$ inside
the band.
\end{remark}

\begin{remark}[Comparison of the two bounds]\label{rem:compare}
Under Assumption~\ref{ass:mono} alone, Proposition~\ref{prop:uniform} gives
$\sup r_K\le R_K(\ws)$. Under Assumption~\ref{ass:convex}, \eqref{eq:edgeK} shows that
the supremum is smaller than this bound by exactly $S((K+\tfrac12)\ws)$. For $K=0$ the
uniform bound $P_{1/2}(\ws)$ therefore exceeds the true worst case by exactly the value
$S(\wN)$ of the spectral density at the Nyquist frequency.
\end{remark}

\begin{remark}[Convexity cannot simply be dropped]\label{rem:necessity}
If $S$ has a peak at a frequency $\omega_p>\wN$, the translate $S(\omega-\ws)$ places an
image of that peak at $\ws-\omega_p$ inside the band, and the maximizer of $\eps$ can be
interior. For $S(\omega)=[(\omega^2-9)^2+\omega^2/4]^{-1}$ and $T=1.4$, so that
$\wN\approx 2.244<3$, numerical evaluation of \eqref{eq:eps} places the maximum of
$\eps$ near $0.67\,\wN$. In such cases Assumption~\ref{ass:convex} fails and only
results that do not rely on it are available.
\end{remark}

\section{Relative aliasing}\label{sec:relative}

Define the share of the folded spectrum that is due to aliasing,
\begin{equation}\label{eq:rho}
\rho(\omega)=\frac{\eps(\omega)}{S(\omega)+\eps(\omega)}=\frac{\eps(\omega)}{S_d(\omega)},
\qquad |\omega|\le\wN ,
\end{equation}
with the convention $0/0=0$. For a symmetric set $B$ in the band, the quantity
$M_T(S,B)=\operatorname*{ess\,sup}_{\omega\in B}\rho(\omega)$ is, in one dimension, the
constant $M_\delta(F,B)$ of Stein (1999, Section 3.8) with $\delta=T$; his Theorem 9
shows that it bounds the fraction of the mean squared error of any best linear
predictor from lattice observations that is attributable to the frequencies in $B$.

\begin{corollary}[Exact value of the relative aliasing supremum]\label{cor:stein}
Suppose Assumption~\ref{ass:convex} holds, and let $\omega_0\in(0,\wN]$ be such that
$S$ is nonincreasing on $[0,\omega_0]$ and $S(\omega_0)>0$. Then
\begin{equation}\label{eq:rhosup}
\rho(\omega)\ \le\ \rho(\omega_0)=\frac{\eps(\omega_0)}{S(\omega_0)+\eps(\omega_0)}
\qquad\text{for all } |\omega|\le\omega_0 .
\end{equation}
If, in addition, $S$ is continuous, then $M_T\bigl(S,[-\omega_0,\omega_0]\bigr)=\rho(\omega_0)$.
At the band edge, $\rho(\wN)\ge\tfrac12$.
\end{corollary}

\begin{proof}
By evenness it suffices to take $0\le\omega\le\omega_0$. Then $S(\omega)\ge S(\omega_0)>0$
and, by Theorem~\ref{thm:main}(i), $0\le\eps(\omega)\le\eps(\omega_0)$. The function
$(s,e)\mapsto e/(s+e)$ is nonincreasing in $s>0$ and nondecreasing in $e\ge 0$, so
\[
\rho(\omega)=\frac{\eps(\omega)}{S(\omega)+\eps(\omega)}
\le\frac{\eps(\omega)}{S(\omega_0)+\eps(\omega)}
\le\frac{\eps(\omega_0)}{S(\omega_0)+\eps(\omega_0)} .
\]
If $S$ is continuous, each $g_m$ in \eqref{eq:pairs} is continuous and, by
\eqref{eq:termwise}, $0\le g_m(\omega)\le 2S((m-\tfrac12)\ws)$ with a summable right-hand
side; the Weierstrass test shows that $\eps$ is continuous on $[0,\wN]$. Then $\rho$ is
continuous at $\omega_0$, and the essential supremum of $\rho$ over
$[-\omega_0,\omega_0]$ equals its supremum $\rho(\omega_0)$. The last statement follows
from $\eps(\wN)\ge S(\wN)$.
\end{proof}

\begin{remark}\label{rem:steinbound}
Stein (1999, equation (53)) bounds $M_\delta(F,b_d(r))$ for a ball of fixed radius $r$
under the two-sided condition $C_0(1+|\omega|)^{-\alpha}\le f(\omega)\le
C_1(1+|\omega|)^{-\alpha}$; the bound involves the ratio $C_1/C_0$ and the lattice sum
$\sum_{j\neq 0}|j|^{-\alpha}$. Corollary~\ref{cor:stein} is of a different kind: under a
shape condition in place of a growth condition, it gives the value of the supremum
itself, for every sub-band up to the Nyquist frequency. The lower bound
$\rho(\wN)\ge\tfrac12$ shows that no bound on relative aliasing over the whole band can
tend to zero with $T$.
\end{remark}

\section{Truncation of the alias sum}\label{sec:trunc}

When no closed form for \eqref{eq:Sd} is available, the folded spectrum is computed in
practice by retaining the translates $|k|\le K$. The preceding results quantify the
error of that approximation.

\begin{corollary}[Alias-truncation error]\label{cor:trunc}
Let $K\ge 1$. Under Assumption~\ref{ass:mono}, for all $|\omega|\le\wN$,
\begin{equation}\label{eq:truncmono}
0\ \le\ S_d(\omega)-\bigl[S(\omega)+\eps_K(\omega)\bigr]=r_K(\omega)\ \le\ R_K(\ws)
\ \le\ \frac{2}{\ws}\int_{(K-\frac12)\ws}^{\infty}S(x)\,dx .
\end{equation}
Under Assumption~\ref{ass:convex}, the worst case over the band is attained at the
Nyquist frequency and equals $R_K(\ws)-S((K+\tfrac12)\ws)$; moreover
\begin{equation}\label{eq:truncconv}
R_K(\ws)\ \le\ \frac{2}{\ws}\int_{K\ws}^{\infty}S(x)\,dx .
\end{equation}
\end{corollary}

\begin{proof}
The first two inequalities in \eqref{eq:truncmono} are Proposition~\ref{prop:uniform}
and the third is Lemma~\ref{lem:conv}. The statement on the worst case is
Theorem~\ref{thm:main}(iii). For \eqref{eq:truncconv}, let $m>K\ge 1$. The interval
$[(m-1)\ws,m\ws]$ lies in $[\wN,\infty)$ and has midpoint $(m-\tfrac12)\ws$, so the
midpoint (Hermite--Hadamard) inequality for the convex function $S$ gives
$S((m-\tfrac12)\ws)\le\ws^{-1}\int_{(m-1)\ws}^{m\ws}S(x)\,dx$. Summing over $m>K$ gives
\eqref{eq:truncconv}.
\end{proof}

\begin{corollary}[Power-law envelope]\label{cor:power}
Suppose Assumption~\ref{ass:mono} holds and $S(x)\le Cx^{-\alpha}$ for all $x\ge\wN$,
with $C>0$ and $\alpha>1$. Then for $K\ge 0$ and $|\omega|\le\wN$,
\begin{equation}\label{eq:powerbound}
r_K(\omega)\ \le\ 2C\,\ws^{-\alpha}\,\zeta\bigl(\alpha,K+\tfrac12\bigr),
\qquad\text{and, for } K\ge 1,\qquad
r_K(\omega)\ \le\ \frac{2C}{\alpha-1}\,\ws^{-\alpha}K^{1-\alpha},
\end{equation}
where $\zeta(s,q)=\sum_{j\ge 0}(j+q)^{-s}$ is the Hurwitz zeta function.
\end{corollary}

\begin{proof}
By Proposition~\ref{prop:uniform},
$r_K(\omega)\le R_K(\ws)\le 2C\ws^{-\alpha}\sum_{m>K}(m-\tfrac12)^{-\alpha}
=2C\ws^{-\alpha}\zeta(\alpha,K+\tfrac12)$. For $K\ge 1$, the function $x^{-\alpha}$ is
convex on $(0,\infty)$, and the midpoint inequality gives
$(m-\tfrac12)^{-\alpha}\le\int_{m-1}^{m}x^{-\alpha}dx$ for $m\ge 2$; summing over $m>K$
gives $\zeta(\alpha,K+\tfrac12)\le K^{1-\alpha}/(\alpha-1)$.
\end{proof}

The bounds \eqref{eq:powerbound} hold at a fixed sampling interval and involve only the
constant $C$ and the exponent $\alpha$ of the envelope. They give the number of
translates needed for a prescribed accuracy $\eta$ in the computed folded spectrum:
$K\ge\bigl[2C/((\alpha-1)\,\eta\,\ws^{\alpha})\bigr]^{1/(\alpha-1)}$ suffices.

\section{Regularly decaying tails and the relation to asymptotic results}
\label{sec:asymp}

\begin{corollary}[Limit as the sampling interval tends to zero]\label{cor:limit}
Suppose $S(x)\sim c\,x^{-\alpha}$ as $x\to\infty$, with $c>0$ and $\alpha>1$. Then for
every fixed $\theta\in[0,1]$,
\begin{equation}\label{eq:limit}
\lim_{T\to 0}\ \ws^{\alpha}\,\eps(\theta\wN)
=c\sum_{k\neq 0}\bigl|k+\tfrac{\theta}{2}\bigr|^{-\alpha}
=c\Bigl[\zeta\bigl(\alpha,1-\tfrac{\theta}{2}\bigr)+\zeta\bigl(\alpha,1+\tfrac{\theta}{2}\bigr)\Bigr].
\end{equation}
At the band edge $\theta=1$ the limit is
$c\,[\zeta(\alpha,\tfrac12)+\zeta(\alpha,\tfrac32)]
=c\,[\,2(2^{\alpha}-1)\zeta(\alpha)-2^{\alpha}\,]$, where $\zeta(\alpha)$ is the Riemann
zeta function.
\end{corollary}

\begin{proof}
There are $x_0>0$ and $C>0$ with $S(x)\le Cx^{-\alpha}$ for $x\ge x_0$. Take $T$ small
enough that $\wN\ge x_0$. For $k\neq 0$,
$|\theta\wN+k\ws|=\ws|k+\tfrac{\theta}{2}|\ge\wN$, so
$\ws^{\alpha}S(\theta\wN+k\ws)\le C|k+\tfrac{\theta}{2}|^{-\alpha}\le
C(|k|-\tfrac12)^{-\alpha}$, which is summable over $k\neq 0$. For each fixed $k\neq 0$,
$\ws^{\alpha}S(\ws(k+\tfrac{\theta}{2}))\to c|k+\tfrac{\theta}{2}|^{-\alpha}$ as
$\ws\to\infty$. Dominated convergence gives the first equality in \eqref{eq:limit}.
Separating $k\ge 1$ and $k\le -1$ gives
$\sum_{k\ge 1}(k+\tfrac{\theta}{2})^{-\alpha}=\zeta(\alpha,1+\tfrac{\theta}{2})$ and
$\sum_{k\ge 1}(k-\tfrac{\theta}{2})^{-\alpha}=\zeta(\alpha,1-\tfrac{\theta}{2})$. For
$\theta=1$, $\zeta(\alpha,\tfrac12)=(2^{\alpha}-1)\zeta(\alpha)$ and
$\zeta(\alpha,\tfrac32)=\zeta(\alpha,\tfrac12)-2^{\alpha}$.
\end{proof}

\begin{remark}[Relation to Brockwell, Ferrazzano and Kl\"uppelberg (2013)]
\label{rem:bfk}
The limit \eqref{eq:limit} is not new. With the discrete-time frequency
$\omega=\theta\pi$, it is the aliasing part of the asymptotic representation in
Theorem 5(a), equation (27), of Brockwell, Ferrazzano and Kl\"uppelberg (2013), which
is established there for spectral densities that are regularly varying at infinity.
Corollary~\ref{cor:limit} is included to make the connection explicit: the exact
identities of Theorem~\ref{thm:main}, which hold at every fixed sampling interval,
reduce in the limit $T\to 0$ to the values of that representation. The bracket in
\eqref{eq:limit} is increasing in $\theta$, so the limiting profile is itself
maximized at the band edge; Theorem~\ref{thm:main} shows that, under a convex tail,
the same ordering holds exactly for each $T$ and not only in the limit.
\end{remark}

\section{Examples}\label{sec:examples}

\begin{example}[Mat\'ern spectra]\label{ex:matern}
Let $S(\omega)=c\,(\kappa^2+\omega^2)^{-\beta}$ with $c,\kappa>0$ and $\beta>\tfrac12$;
the Mat\'ern family with smoothness $\nu$ corresponds to $\beta=\nu+\tfrac12$. Then
\[
S''(\omega)=2\beta c\,(\kappa^2+\omega^2)^{-\beta-2}\bigl[(2\beta+1)\omega^2-\kappa^2\bigr],
\]
so $S$ is convex on $[\kappa/\sqrt{2\beta+1},\infty)$ and
Assumption~\ref{ass:convex} holds whenever
\[
\wN=\frac{\pi}{T}\ \ge\ \frac{\kappa}{\sqrt{2\beta+1}} .
\]
Since $S$ is also continuous and decreasing on $[0,\infty)$,
Theorem~\ref{thm:main} and Corollary~\ref{cor:stein} apply for every
$\omega_0\in(0,\wN]$. The envelope of Corollary~\ref{cor:power} holds with $C=c$ and
$\alpha=2\beta$. For non-integer $\beta$ the folded spectrum has no elementary closed
form, and the results above are the available explicit statements.
\end{example}

\begin{example}[Rational spectra with simple quadratic factors]\label{ex:rational}
For $S(\omega)=c/(\kappa^2+\omega^2)$, which is the case $\beta=1$ of
Example~\ref{ex:matern}, the folded sum is elementary:
\[
\eps(\omega)=c\left[\frac{T}{2\kappa}\,
\frac{\sinh(\kappa T)}{\cosh(\kappa T)-\cos(\omega T)}-\frac{1}{\kappa^2+\omega^2}\right],
\qquad
\eps(\wN)=c\left[\frac{T}{2\kappa}\tanh\Bigl(\frac{\kappa T}{2}\Bigr)
-\frac{1}{\kappa^2+\wN^2}\right].
\]
The second expression agrees with \eqref{eq:edge}, since here
$P_{1/2}(\ws)=c\,(T/2\kappa)\tanh(\kappa T/2)$. For rational spectra the theorem
therefore adds no new formula; its content in that class is the location of the
maximum and the ordering across the band, and the class serves as a check on the
general identities. Spectra that are sums of such terms with coefficients of mixed
sign, such as $S(\omega)=1/(\omega^4+4)$, are
covered whenever the sum is convex beyond $\wN$.
\end{example}

\section{Implications for Whittle estimation}\label{sec:whittle}

\subsection{Whittle contrasts with and without alias correction}

Let $\{S_\theta:\theta\in\Theta\}$ be a parametric family of continuous-time spectral
densities and let the data be $X_n=X(nT)$, $n=1,\dots,N$, from the process with
spectral density $S_{\theta_0}$. In the discrete-time frequency
$\lambda=\omega T\in(-\pi,\pi]$, the sampled sequence has spectral density
\begin{equation}\label{eq:f0}
f_0(\lambda)=\frac1T\Bigl[S_{\theta_0}(\lambda/T)+\eps_{\theta_0}(\lambda/T)\Bigr],
\end{equation}
where $\eps_\theta$ is the aliasing error of $S_\theta$. A Whittle estimator is
obtained by fitting a candidate family $g_\theta$ to the periodogram $I_N$ over a
symmetric frequency set $\Lambda=[-\lambda_0,\lambda_0]$, $0<\lambda_0\le\pi$, through
the contrast $\sum_{\lambda_j\in\Lambda}\{\log g_\theta(\lambda_j)+I_N(\lambda_j)/g_\theta(\lambda_j)\}$.
We consider the candidates
\begin{equation}\label{eq:gK}
g^{(K)}_\theta(\lambda)=\frac1T\Bigl[S_\theta(\lambda/T)+\eps_{K,\theta}(\lambda/T)\Bigr],
\qquad K=0,1,2,\dots,\infty ,
\end{equation}
where $\eps_{0,\theta}=0$ and $\eps_{\infty,\theta}=\eps_\theta$. The case $K=0$
ignores aliasing altogether and is referred to as the naive candidate; $K=\infty$ is
the correctly specified folded spectrum; finite $K\ge1$ retains the translates
$|k|\le K$, which is what is done in practice when the folded sum has no closed form.
The population counterpart of the contrast is
\begin{equation}\label{eq:LK}
L_K(\theta)=\frac{1}{2\lambda_0}\int_{-\lambda_0}^{\lambda_0}
\Bigl\{\log g^{(K)}_\theta(\lambda)+\frac{f_0(\lambda)}{g^{(K)}_\theta(\lambda)}\Bigr\}d\lambda ,
\end{equation}
and its minimizer $\theta^*_K$ is the pseudo-true parameter. Under standard regularity
conditions for Whittle estimation in misspecified models (Dahlhaus and Wefelmeyer,
1996), the Whittle estimator based on $g^{(K)}_\theta$ converges to $\theta^*_K$, so
that $\theta^*_K-\theta_0$ is its asymptotic bias. For $K=\infty$, $\theta^*_\infty=\theta_0$.

The departure of the candidate from the truth at $\theta_0$ is measured by the ratio
\begin{equation}\label{eq:delta}
\delta_K(\omega)=\frac{f_0(\omega T)}{g^{(K)}_{\theta_0}(\omega T)}-1
=\frac{r_K(\omega)}{S_{\theta_0}(\omega)+\eps_{K,\theta_0}(\omega)}\ \ge 0,
\qquad |\omega|\le\wN ,
\end{equation}
in which $r_K$ is the alias-truncation remainder of $S_{\theta_0}$. For the naive
candidate, $\delta_0=\eps/S$.

\subsection{The score at the true parameter}

\begin{proposition}[Score identity]\label{prop:score}
Suppose $g^{(K)}_\theta(\lambda)$ is positive and differentiable in $\theta$ at
$\theta_0$, with $\nabla_\theta\log g^{(K)}_{\theta}$ dominated near $\theta_0$ by a
function integrable on $\Lambda$. Then
\begin{equation}\label{eq:score}
\nabla L_K(\theta_0)=-\frac{1}{2\lambda_0}\int_{-\lambda_0}^{\lambda_0}
\delta_K(\lambda/T)\,\nabla_\theta\log g^{(K)}_{\theta_0}(\lambda)\,d\lambda ,
\end{equation}
and, for each coordinate $j$,
\begin{equation}\label{eq:scorebound}
\bigl|\partial_jL_K(\theta_0)\bigr|\ \le\
\Bigl[\sup_{|\omega|\le\lambda_0/T}\delta_K(\omega)\Bigr]\,
\frac{1}{2\lambda_0}\int_{-\lambda_0}^{\lambda_0}
\bigl|\partial_j\log g^{(K)}_{\theta_0}(\lambda)\bigr|\,d\lambda .
\end{equation}
\end{proposition}

\begin{proof}
Differentiating the integrand of \eqref{eq:LK} gives
$\nabla_\theta\{\log g_\theta+f_0/g_\theta\}=(1-f_0/g_\theta)\nabla_\theta\log g_\theta$.
At $\theta_0$, $1-f_0/g^{(K)}_{\theta_0}=-\delta_K$ by \eqref{eq:delta}. The domination
condition permits differentiation under the integral, which gives \eqref{eq:score};
\eqref{eq:scorebound} follows because $\delta_K\ge0$.
\end{proof}

The score of the misspecified contrast at the true parameter is therefore a weighted
integral of $\delta_K$, and it vanishes when $\delta_K$ does. To first order,
\begin{equation}\label{eq:firstorder}
\theta^*_K-\theta_0\ \approx\ -\bigl[\nabla^2L_K(\theta_0)\bigr]^{-1}\nabla L_K(\theta_0).
\end{equation}
Expression \eqref{eq:firstorder} is an approximation and not a bound; its accuracy is
examined numerically in Section~\ref{sec:mc}.

\subsection{Exact values and bounds for the misspecification ratio}

\begin{proposition}[Misspecification ratio]\label{prop:delta}
Suppose $S_{\theta_0}$ satisfies Assumption~\ref{ass:convex}, and let $\omega_0\in(0,\wN]$ be such
that $S_{\theta_0}$ is nonincreasing on $[0,\omega_0]$ with $S_{\theta_0}(\omega_0)>0$.
Write $S=S_{\theta_0}$. Then:
\begin{enumerate}
\item[(a)] for the naive candidate,
$\displaystyle\sup_{|\omega|\le\omega_0}\delta_0(\omega)=\frac{\eps(\omega_0)}{S(\omega_0)}$,
and at the band edge $\delta_0(\wN)\ge1$;
\item[(b)] for $K\ge1$,
\begin{equation}\label{eq:deltaK}
\sup_{|\omega|\le\omega_0}\delta_K(\omega)\ \le\ \frac{r_K(\omega_0)}{S(\omega_0)}
\ \le\ \frac{R_K(\ws)-S\bigl((K+\tfrac12)\ws\bigr)}{S(\omega_0)} .
\end{equation}
\end{enumerate}
\end{proposition}

\begin{proof}
By Theorem~\ref{thm:main}(i), $\eps$ and $r_K$ are even and nondecreasing on $[0,\wN]$, while $S$
is positive and nonincreasing on $[0,\omega_0]$. Hence $\eps/S$ and $r_K/S$ are
nondecreasing on $[0,\omega_0]$, which gives (a) and, since $\eps_K\ge0$ implies
$\delta_K\le r_K/S$, the first inequality in \eqref{eq:deltaK}. The second follows
from $r_K(\omega_0)\le r_K(\wN)$ and Theorem~\ref{thm:main}(iii). Finally
$\delta_0(\wN)=\eps(\wN)/S(\wN)\ge1$ by Theorem~\ref{thm:main}.
\end{proof}

\begin{corollary}[Limits as $T\to0$]\label{cor:D}
Suppose $S_{\theta_0}(x)\sim c\,x^{-\alpha}$ as $x\to\infty$, with $c>0$ and $\alpha>1$.
Then for every fixed $\theta\in(0,1]$,
\begin{equation}\label{eq:D}
\lim_{T\to0}\delta_0(\theta\wN)=D_\alpha(\theta):=
\Bigl(\frac{\theta}{2}\Bigr)^{\alpha}
\Bigl[\zeta\bigl(\alpha,1-\tfrac{\theta}{2}\bigr)+\zeta\bigl(\alpha,1+\tfrac{\theta}{2}\bigr)\Bigr],
\qquad D_\alpha(1)=2\bigl(1-2^{-\alpha}\bigr)\zeta(\alpha)-1 ,
\end{equation}
and, for $K\ge1$,
\begin{equation}\label{eq:DK}
\lim_{T\to0}\delta_K(\wN)=
\frac{2\zeta(\alpha,K+\tfrac12)-(K+\tfrac12)^{-\alpha}}
{2\zeta(\alpha,\tfrac12)-2\zeta(\alpha,K+\tfrac12)+(K+\tfrac12)^{-\alpha}},
\qquad
\lim_{T\to0}\frac{r_K(\wN)}{S(\wN)}\ \le\ \frac{2^{1-\alpha}}{\alpha-1}\,K^{1-\alpha}.
\end{equation}
For a fixed frequency $\omega_0>0$ that does not scale with $T$,
$\delta_0(\omega_0)=O(\ws^{-\alpha})\to0$.
\end{corollary}

\begin{proof}
By Corollary~\ref{cor:limit}, $\ws^{\alpha}\eps(\theta\wN)\to c[\zeta(\alpha,1-\theta/2)+\zeta(\alpha,1+\theta/2)]$,
and $\ws^{\alpha}S(\theta\wN)=\ws^{\alpha}S(\theta\ws/2)\to c(\theta/2)^{-\alpha}$; the
ratio gives \eqref{eq:D}, and the value at $\theta=1$ follows from
$\zeta(\alpha,\tfrac12)+\zeta(\alpha,\tfrac32)=2(2^{\alpha}-1)\zeta(\alpha)-2^{\alpha}$.
At $\omega=\wN$ the arguments of $S$ in the folded sum are $(k+\tfrac12)\ws$,
$k\in\Z$. The translates $|k|\le K$ contribute the values $|k+\tfrac12|=\tfrac12,\dots,K-\tfrac12$
twice and $K+\tfrac12$ once; the remaining translates contribute $K+\tfrac12$ once and
every larger half-integer twice. The same dominated-convergence argument as in
Corollary~\ref{cor:limit} then gives the first limit in \eqref{eq:DK}, and
$\ws^{\alpha}r_K(\wN)\to c[2\zeta(\alpha,K+\tfrac12)-(K+\tfrac12)^{-\alpha}]
\le 2c\,K^{1-\alpha}/(\alpha-1)$ by the midpoint inequality used in Corollary~\ref{cor:power}, while
$\ws^{\alpha}S(\wN)\to c\,2^{\alpha}$. The last statement follows from
$\eps(\omega_0)\le P_{1/2}(\ws)=O(\ws^{-\alpha})$ and $S(\omega_0)>0$ fixed.
\end{proof}

\begin{remark}[Three consequences]\label{rem:three}
(i) The limits in \eqref{eq:D} and \eqref{eq:DK} do not depend on $T$, on $c$, or on
any feature of $S$ other than the tail exponent. Over the full band, the naive
candidate is misspecified by a factor of at least two at the Nyquist frequency however
fine the sampling, since $D_\alpha(1)>1$; sampling more finely does not remove the
misspecification of the naive Whittle contrast, it only moves it to higher physical
frequencies. (ii) Restricting the contrast to the fraction $\theta$ of the band
replaces $D_\alpha(1)$ by $D_\alpha(\theta)$, and restricting it to a fixed physical
band $[-\omega_0,\omega_0]$ makes the misspecification vanish at the rate
$\ws^{-\alpha}$. Proposition~\ref{prop:delta}(a) gives the exact supremum in either
case at finite $T$. (iii) For the truncated candidate, the bound in \eqref{eq:DK}
shows that $K\ge[2^{1-\alpha}/((\alpha-1)\eta)]^{1/(\alpha-1)}$ translates suffice, in
the limit, for $\sup\delta_K\le\eta$, and this number also does not depend on $T$.
For $\eta=0.01$ it is $50$ when $\alpha=2$ and $2$ when $\alpha=4$.
\end{remark}

\section{Monte Carlo study}\label{sec:mc}

\subsection{Design}

The process is Gaussian with the Mat\'ern covariance
$R(\tau)=\sigma^2\,2^{1-\nu}\Gamma(\nu)^{-1}(\kappa|\tau|)^{\nu}K_\nu(\kappa|\tau|)$,
whose spectral density under the convention $S(\omega)=\int R(\tau)e^{-i\omega\tau}d\tau$ is
\[
S_\theta(\omega)=\sigma^2\,\frac{2\sqrt{\pi}\,\Gamma(\nu+\tfrac12)}{\Gamma(\nu)}\,
\kappa^{2\nu}\,(\kappa^2+\omega^2)^{-\nu-1/2},\qquad\theta=(\sigma^2,\kappa,\nu),
\]
so that the tail exponent is $\alpha=2\nu+1$. The true values are $\sigma_0^2=1$,
$\kappa_0=1$ and $\nu_0\in\{0.5,1.0,1.5\}$, that is, $\alpha\in\{2,3,4\}$. The
convexity condition of Assumption~\ref{ass:convex} is $\wN\ge\kappa_0/\sqrt{2\nu_0+2}$ and holds in
every configuration. Two designs are used. In Design~A the smoothness $\nu$ is known
and $(\sigma^2,\kappa)$ are estimated, with $T\in\{0.25,0.5,1\}$. In Design~B all three
parameters are estimated, with $T\in\{0.1,0.25\}$; coarser sampling is excluded from
Design~B because $\nu$ is then weakly identified even by the correctly specified
estimator. In each configuration $N=1024$ observations are generated exactly, by
multiplying standard normal vectors by the Cholesky factor of the covariance matrix
$[R((i-j)T)]$, in $1000$ independent replications (seed $456$).

Five estimators are compared, all based on the same periodogram, computed with a Hann
taper at the Fourier frequencies $2\pi j/N$, $0<j<N/2$: the naive estimator ($K=0$,
full band); the sub-band naive estimator ($K=0$, $\lambda_0=\pi/2$, the lower half of
the band); the truncated estimators with $K=1$ and $K=5$; and the folded estimator
($K=\infty$), computed with $30$ translates on each side and a midpoint-rule
correction for the remainder. The taper is used to keep spectral leakage from
confounding the comparison. Contrasts are minimized over the logarithms of the
parameters by a quasi-Newton method started at the true values. Pseudo-true
parameters $\theta^*_K$ are obtained by minimizing \eqref{eq:LK} numerically on a grid
of $8192$ frequencies.

\subsection{Misspecification at the true parameter}

\begin{figure}[t]
\centering
\includegraphics[width=\textwidth]{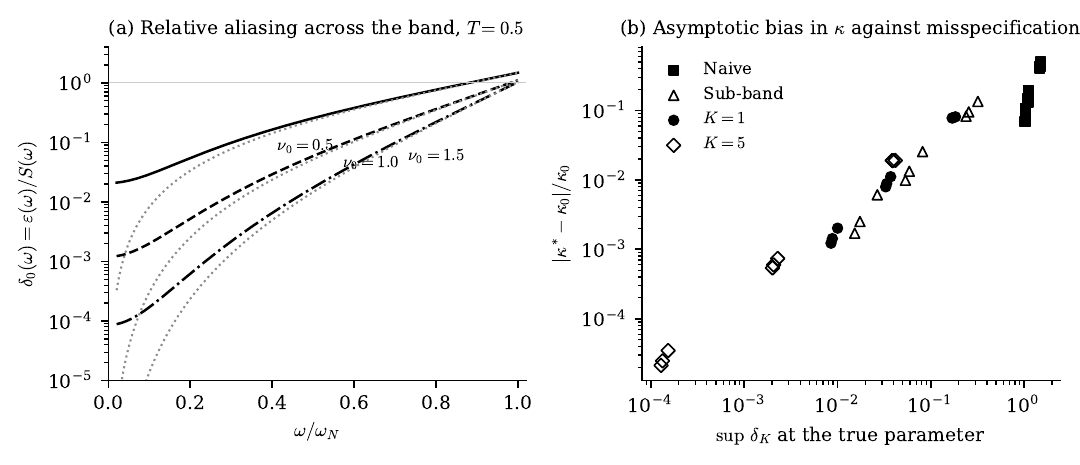}
\caption{(a) The naive misspecification ratio $\delta_0=\eps/S$ for the Mat\'ern
model at $T=0.5$ (black), with the limiting profile $D_\alpha(\theta)$ of
\eqref{eq:D} (gray, dotted); the horizontal line marks $\delta_0=1$. (b) Relative
asymptotic bias of $\kappa$ in Design~A against $\sup\delta_K$, one point per
estimator and configuration.}
\label{fig:whittle}
\end{figure}

Table~\ref{tab:delta} reports $\sup\delta_K$ over the band used by each estimator,
together with the bounds of Proposition~\ref{prop:delta} and the limits of
Corollary~\ref{cor:D}. For the naive and sub-band estimators the entries are the
exact values $\eps(\omega_0)/S(\omega_0)$ of Proposition~\ref{prop:delta}(a). They
are close to their $T\to0$ limits already at $T=0.25$ and vary little with $T$. The
naive misspecification is $1.47$, $1.10$ and $1.03$ for $\alpha=2,3,4$; halving the
band reduces it to $0.24$, $0.05$ and $0.015$. For the truncated estimators the bound
\eqref{eq:deltaK} exceeds the realized supremum by a factor between $2.0$ and $2.4$,
because it discards $\eps_K$ in the denominator of \eqref{eq:delta}. In all
configurations examined, $\delta_K$ was found numerically to be increasing on
$[0,\wN]$ with its maximum at the band edge, so that the first limit in \eqref{eq:DK}
describes the realized supremum; this monotonicity of $\delta_K$ for $K\ge1$ is a
numerical observation and is not proved here. Panel~(a) of Figure~\ref{fig:whittle}
shows $\delta_0$ across the band.

\begin{table}[t]
\centering\small
\caption{Misspecification ratio at the true parameter. Entries are
$\sup\delta_K$ over the band used by each estimator; ``bound'' is the right-hand side
of \eqref{eq:deltaK} with $\omega_0=\wN$. Rows $T\to0$ give the limits $D_\alpha(1)$,
$D_\alpha(\tfrac12)$ and \eqref{eq:DK}, with $\alpha=2\nu_0+1$.}
\label{tab:delta}
\begin{tabular}{cc cc cc cc}
\toprule
 & & Naive & Sub-band & \multicolumn{2}{c}{$K=1$} & \multicolumn{2}{c}{$K=5$}\\
\cmidrule(lr){5-6}\cmidrule(lr){7-8}
$\nu_0$ & $T$ & exact & exact & realized & bound & realized & bound\\
\midrule
0.5 & 0.25 & 1.470 & 0.239 & 0.1697 & 0.3584 & 0.0387 & 0.0920 \\
0.5 & 0.50 & 1.478 & 0.256 & 0.1726 & 0.3649 & 0.0393 & 0.0937 \\
0.5 & 1.00 & 1.511 & 0.320 & 0.1841 & 0.3905 & 0.0417 & 0.1006 \\
0.5 & $T\to0$ & 1.467 & 0.234 & 0.1688 & & 0.0385 & \\[3pt]
1.0 & 0.25 & 1.104 & 0.054 & 0.0330 & 0.0671 & 0.0020 & 0.0042 \\
1.0 & 0.50 & 1.107 & 0.059 & 0.0338 & 0.0689 & 0.0021 & 0.0044 \\
1.0 & 1.00 & 1.118 & 0.082 & 0.0373 & 0.0761 & 0.0023 & 0.0049 \\
1.0 & $T\to0$ & 1.104 & 0.052 & 0.0327 & & 0.0020 & \\[3pt]
1.5 & 0.25 & 1.029 & 0.015 & 0.0085 & 0.0172 & 0.0001 & 0.0003 \\
1.5 & 0.50 & 1.030 & 0.017 & 0.0088 & 0.0178 & 0.0001 & 0.0003 \\
1.5 & 1.00 & 1.034 & 0.027 & 0.0101 & 0.0203 & 0.0002 & 0.0003 \\
1.5 & $T\to0$ & 1.029 & 0.015 & 0.0085 & & 0.0001 & \\
\bottomrule
\end{tabular}
\end{table}

\subsection{Design A: smoothness known}

Table~\ref{tab:A} gives, for $\kappa$ and $\sigma^2$, the relative asymptotic bias
implied by the pseudo-true parameter and the Monte Carlo relative bias, standard
deviation and root mean squared error. Four features stand out.

First, the naive estimator of $\kappa$ has an asymptotic bias of $41$ to $50$ percent
when $\nu_0=0.5$, $13$ to $20$ percent when $\nu_0=1$, and $7$ to $11$ percent when
$\nu_0=1.5$. The bias does not diminish as $T$ decreases from $1$ to $0.25$, in
agreement with Remark~\ref{rem:three}(i). Its root mean squared error is between
$1.5$ and $4.9$ times that of the folded estimator.

Second, the Monte Carlo means track the pseudo-true values. Across the $45$
estimator and configuration pairs, the mean of $\hat\kappa$ exceeds $\kappa^*_K$ by
between $0.001$ and $0.038$; the folded estimator, for which $\kappa^*=\kappa_0$,
itself shows a finite-sample bias of $0.4$ to $1.3$ percent, so that most of the
discrepancy is common to all estimators and is not due to aliasing.

Third, a small number of translates removes most of the bias when the spectrum decays
quickly and not otherwise. With $K=1$ the asymptotic bias in $\kappa$ is about $8$
percent for $\nu_0=0.5$, about $1$ percent for $\nu_0=1$ and at most $0.2$ percent
for $\nu_0=1.5$; with $K=5$ it is $1.9$, $0.1$ and $0.0$ percent. This ordering is
the one given by the realized values of $\sup\delta_K$ in Table~\ref{tab:delta}, and
panel~(b) of Figure~\ref{fig:whittle} shows that, across estimators and
configurations, the asymptotic bias in $\kappa$ is close to proportional to
$\sup\delta_K$ over four orders of magnitude.

Fourth, the sub-band estimator reduces the asymptotic bias to a level comparable with
$K=1$ without any alias computation, at the cost of a larger variance: its standard
deviation for $\kappa$ exceeds that of the folded estimator by a factor of $1.1$ to
$2.4$, the loss being greatest at $T=1$.

The first-order approximation \eqref{eq:firstorder} reproduces $\kappa^*_K$ to within
$0.02$ whenever $\sup\delta_K\le0.26$. For the naive full-band estimator, where
$\sup\delta_0>1$, it is not reliable.

\begin{table}[p]
\centering\footnotesize
\caption{Design A ($\nu$ known). ``Asy.'' is the relative asymptotic bias
$100(\theta^*_K-\theta_0)/\theta_0$; ``MC'' is the Monte Carlo relative bias in
percent; SD and RMSE are in levels. $N=1024$, $1000$ replications. Monte Carlo standard
errors of the means are SD$/\sqrt{1000}$.}
\label{tab:A}
\begin{tabular}{ccl rrrr rrrr}
\toprule
 & & & \multicolumn{4}{c}{$\kappa$} & \multicolumn{4}{c}{$\sigma^2$}\\
\cmidrule(lr){4-7}\cmidrule(lr){8-11}
$\nu_0$ & $T$ & Estimator & Asy. & MC & SD & RMSE & Asy. & MC & SD & RMSE\\
\midrule
0.5 & 0.25 & Naive & 40.6 & 42.6 & 0.200 & 0.471 & 7.6 & 8.1 & 0.126 & 0.150 \\
 &  & Sub-band & 8.3 & 10.7 & 0.182 & 0.211 & 3.4 & 4.1 & 0.127 & 0.133 \\
 &  & $K=1$ & 7.8 & 9.2 & 0.150 & 0.176 & 1.8 & 2.4 & 0.127 & 0.129 \\
 &  & $K=5$ & 1.9 & 3.3 & 0.142 & 0.146 & 0.5 & 1.1 & 0.127 & 0.127 \\
 &  & Folded & 0.0 & 1.3 & 0.140 & 0.140 & 0.0 & 0.6 & 0.127 & 0.127 \\[3pt]
0.5 & 0.50 & Naive & 43.1 & 44.4 & 0.178 & 0.479 & 16.6 & 17.0 & 0.091 & 0.193 \\
 &  & Sub-band & 9.5 & 11.0 & 0.172 & 0.204 & 7.7 & 8.3 & 0.100 & 0.130 \\
 &  & $K=1$ & 7.9 & 8.8 & 0.127 & 0.155 & 3.8 & 4.1 & 0.092 & 0.101 \\
 &  & $K=5$ & 1.9 & 2.8 & 0.120 & 0.123 & 0.9 & 1.3 & 0.092 & 0.093 \\
 &  & Folded & 0.0 & 0.9 & 0.117 & 0.118 & 0.0 & 0.3 & 0.092 & 0.092 \\[3pt]
0.5 & 1.00 & Naive & 49.7 & 50.7 & 0.188 & 0.541 & 39.5 & 40.1 & 0.090 & 0.411 \\
 &  & Sub-band & 13.5 & 17.3 & 0.267 & 0.318 & 20.4 & 23.1 & 0.161 & 0.282 \\
 &  & $K=1$ & 8.1 & 8.7 & 0.120 & 0.148 & 7.8 & 8.2 & 0.073 & 0.110 \\
 &  & $K=5$ & 1.9 & 2.5 & 0.112 & 0.115 & 1.9 & 2.3 & 0.071 & 0.075 \\
 &  & Folded & 0.0 & 0.5 & 0.110 & 0.110 & 0.0 & 0.3 & 0.071 & 0.071 \\[3pt]
1.0 & 0.25 & Naive & 13.3 & 14.4 & 0.108 & 0.180 & -3.3 & -3.3 & 0.160 & 0.164 \\
 &  & Sub-band & 1.0 & 2.1 & 0.108 & 0.110 & -0.1 & 0.1 & 0.168 & 0.168 \\
 &  & $K=1$ & 0.8 & 1.8 & 0.095 & 0.096 & -0.2 & -0.1 & 0.168 & 0.167 \\
 &  & $K=5$ & 0.1 & 1.0 & 0.094 & 0.095 & 0.0 & 0.1 & 0.168 & 0.168 \\
 &  & Folded & 0.0 & 1.0 & 0.094 & 0.094 & 0.0 & 0.1 & 0.168 & 0.168 \\[3pt]
1.0 & 0.50 & Naive & 15.0 & 15.8 & 0.090 & 0.182 & -0.9 & -1.0 & 0.113 & 0.114 \\
 &  & Sub-band & 1.3 & 2.6 & 0.104 & 0.107 & 0.5 & 0.4 & 0.117 & 0.117 \\
 &  & $K=1$ & 0.9 & 1.6 & 0.076 & 0.078 & 0.0 & -0.1 & 0.118 & 0.117 \\
 &  & $K=5$ & 0.1 & 0.8 & 0.075 & 0.076 & 0.0 & 0.0 & 0.118 & 0.118 \\
 &  & Folded & 0.0 & 0.7 & 0.075 & 0.076 & 0.0 & 0.0 & 0.118 & 0.118 \\[3pt]
1.0 & 1.00 & Naive & 19.5 & 20.2 & 0.093 & 0.223 & 5.8 & 6.1 & 0.080 & 0.101 \\
 &  & Sub-band & 2.6 & 3.8 & 0.136 & 0.141 & 2.7 & 3.2 & 0.087 & 0.093 \\
 &  & $K=1$ & 1.1 & 1.7 & 0.072 & 0.074 & 0.5 & 0.7 & 0.083 & 0.083 \\
 &  & $K=5$ & 0.1 & 0.7 & 0.071 & 0.071 & 0.0 & 0.3 & 0.083 & 0.083 \\
 &  & Folded & 0.0 & 0.6 & 0.071 & 0.071 & 0.0 & 0.2 & 0.083 & 0.083 \\[3pt]
1.5 & 0.25 & Naive & 6.9 & 7.4 & 0.078 & 0.107 & -4.7 & -3.6 & 0.184 & 0.188 \\
 &  & Sub-band & 0.2 & 0.3 & 0.080 & 0.080 & -0.1 & 1.4 & 0.196 & 0.197 \\
 &  & $K=1$ & 0.1 & 0.5 & 0.073 & 0.073 & -0.1 & 1.2 & 0.195 & 0.195 \\
 &  & $K=5$ & 0.0 & 0.4 & 0.073 & 0.073 & 0.0 & 1.3 & 0.195 & 0.195 \\
 &  & Folded & 0.0 & 0.4 & 0.073 & 0.073 & 0.0 & 1.3 & 0.195 & 0.195 \\[3pt]
1.5 & 0.50 & Naive & 7.9 & 8.4 & 0.062 & 0.105 & -3.7 & -4.0 & 0.128 & 0.134 \\
 &  & Sub-band & 0.3 & 0.9 & 0.076 & 0.077 & 0.0 & -0.2 & 0.137 & 0.137 \\
 &  & $K=1$ & 0.1 & 0.6 & 0.057 & 0.057 & -0.1 & -0.3 & 0.135 & 0.135 \\
 &  & $K=5$ & 0.0 & 0.4 & 0.057 & 0.057 & 0.0 & -0.2 & 0.135 & 0.135 \\
 &  & Folded & 0.0 & 0.4 & 0.057 & 0.057 & 0.0 & -0.2 & 0.135 & 0.135 \\[3pt]
1.5 & 1.00 & Naive & 10.7 & 11.2 & 0.063 & 0.128 & -0.8 & -0.8 & 0.092 & 0.092 \\
 &  & Sub-band & 0.6 & 1.5 & 0.098 & 0.099 & 0.4 & 0.5 & 0.096 & 0.096 \\
 &  & $K=1$ & 0.2 & 0.6 & 0.053 & 0.054 & 0.0 & -0.1 & 0.096 & 0.095 \\
 &  & $K=5$ & 0.0 & 0.4 & 0.053 & 0.053 & 0.0 & -0.1 & 0.096 & 0.096 \\
 &  & Folded & 0.0 & 0.4 & 0.053 & 0.053 & 0.0 & -0.1 & 0.096 & 0.096 \\
\bottomrule
\end{tabular}
\end{table}

\subsection{Design B: smoothness estimated}

Table~\ref{tab:B} reports the pseudo-true values and the Monte Carlo mean, standard
deviation and root mean squared error of $\hat\nu$ and $\hat\kappa$ when all three
parameters are estimated. Aliasing raises the sampled spectrum near the Nyquist
frequency, and the naive contrast accommodates this by lowering the fitted
smoothness: the pseudo-true value of $\nu$ is $0.33$ ($T=0.1$) and $0.27$ ($T=0.25$)
when $\nu_0=0.5$; $0.88$ and $0.83$ when $\nu_0=1$; and $1.41$ and $1.36$ when
$\nu_0=1.5$. The pseudo-true value of $\kappa$ lies between $0.62$ and $0.87$. The
direction of the bias in $\kappa$ is therefore the reverse of that in Design~A, where
$\nu$ is held at its true value. The Monte Carlo means of the naive estimator agree
with these pseudo-true values to within $0.004$ for $\nu$ and $0.04$ for $\kappa$, and
the standard deviation of $\hat\nu$ is small relative to its bias, so that the root
mean squared error of the naive $\hat\nu$ is $2.0$ to $3.8$ times that of the folded
estimator.

With $K=1$ the pseudo-true smoothness is within $0.05$ of the truth when $\nu_0=0.5$
and within $0.01$ when $\nu_0\ge1$; with $K=5$ it is within $0.011$ in every case.
The sub-band estimator removes most of the asymptotic bias, but with $\nu$ unknown it
discards the frequencies that are most informative about smoothness: its standard
deviation for $\hat\nu$ is $1.9$ to $3.0$ times that of the folded estimator, and
its root mean squared error for $\hat\nu$ exceeds that of the $K=1$ estimator in
every configuration. One replication in $6000$ produced an estimate on the boundary
of the parameter box.

\begin{table}[p]
\centering\footnotesize
\caption{Design B ($\nu$ estimated). ``$\theta^*$'' is the pseudo-true value; Mean, SD
and RMSE are Monte Carlo quantities. True values $\kappa_0=1$ and $\nu_0$ as shown.
$N=1024$, $1000$ replications.}
\label{tab:B}
\begin{tabular}{ccl rrrr rrrr}
\toprule
 & & & \multicolumn{4}{c}{$\nu$} & \multicolumn{4}{c}{$\kappa$}\\
\cmidrule(lr){4-7}\cmidrule(lr){8-11}
$\nu_0$ & $T$ & Estimator & $\nu^*$ & Mean & SD & RMSE & $\kappa^*$ & Mean & SD & RMSE\\
\midrule
0.5 & 0.10 & Naive & 0.331 & 0.334 & 0.045 & 0.172 & 0.619 & 0.659 & 0.213 & 0.402 \\
 &  & Sub-band & 0.445 & 0.461 & 0.101 & 0.108 & 0.904 & 0.989 & 0.368 & 0.368 \\
 &  & $K=1$ & 0.464 & 0.468 & 0.049 & 0.058 & 0.920 & 0.972 & 0.279 & 0.280 \\
 &  & $K=5$ & 0.492 & 0.495 & 0.046 & 0.047 & 0.981 & 1.035 & 0.286 & 0.288 \\
 &  & Folded & 0.500 & 0.504 & 0.045 & 0.045 & 1.000 & 1.054 & 0.286 & 0.291 \\[3pt]
0.5 & 0.25 & Naive & 0.265 & 0.269 & 0.060 & 0.238 & 0.638 & 0.669 & 0.197 & 0.385 \\
 &  & Sub-band & 0.412 & 0.449 & 0.195 & 0.202 & 0.906 & 0.989 & 0.407 & 0.407 \\
 &  & $K=1$ & 0.452 & 0.459 & 0.072 & 0.083 & 0.932 & 0.973 & 0.255 & 0.257 \\
 &  & $K=5$ & 0.489 & 0.496 & 0.069 & 0.069 & 0.985 & 1.026 & 0.257 & 0.258 \\
 &  & Folded & 0.500 & 0.507 & 0.066 & 0.066 & 1.000 & 1.041 & 0.255 & 0.258 \\[3pt]
1.0 & 0.10 & Naive & 0.883 & 0.887 & 0.049 & 0.123 & 0.795 & 0.819 & 0.173 & 0.250 \\
 &  & Sub-band & 0.988 & 1.002 & 0.101 & 0.101 & 0.984 & 1.030 & 0.256 & 0.257 \\
 &  & $K=1$ & 0.993 & 0.996 & 0.052 & 0.052 & 0.988 & 1.017 & 0.203 & 0.204 \\
 &  & $K=5$ & 1.000 & 1.003 & 0.051 & 0.051 & 0.999 & 1.029 & 0.204 & 0.206 \\
 &  & Folded & 1.000 & 1.004 & 0.051 & 0.051 & 1.000 & 1.030 & 0.204 & 0.206 \\[3pt]
1.0 & 0.25 & Naive & 0.825 & 0.829 & 0.067 & 0.183 & 0.792 & 0.813 & 0.153 & 0.242 \\
 &  & Sub-band & 0.978 & 1.002 & 0.196 & 0.196 & 0.982 & 1.022 & 0.274 & 0.275 \\
 &  & $K=1$ & 0.990 & 0.995 & 0.076 & 0.076 & 0.988 & 1.014 & 0.181 & 0.181 \\
 &  & $K=5$ & 0.999 & 1.005 & 0.075 & 0.075 & 0.999 & 1.025 & 0.180 & 0.182 \\
 &  & Folded & 1.000 & 1.006 & 0.075 & 0.075 & 1.000 & 1.026 & 0.180 & 0.182 \\[3pt]
1.5 & 0.10 & Naive & 1.407 & 1.409 & 0.050 & 0.104 & 0.869 & 0.890 & 0.136 & 0.175 \\
 &  & Sub-band & 1.497 & 1.498 & 0.098 & 0.098 & 0.997 & 1.019 & 0.186 & 0.186 \\
 &  & $K=1$ & 1.498 & 1.501 & 0.051 & 0.051 & 0.998 & 1.023 & 0.151 & 0.153 \\
 &  & $K=5$ & 1.500 & 1.502 & 0.051 & 0.051 & 1.000 & 1.025 & 0.151 & 0.153 \\
 &  & Folded & 1.500 & 1.502 & 0.051 & 0.051 & 1.000 & 1.025 & 0.151 & 0.153 \\[3pt]
1.5 & 0.25 & Naive & 1.355 & 1.358 & 0.070 & 0.159 & 0.863 & 0.875 & 0.111 & 0.168 \\
 &  & Sub-band & 1.494 & 1.522 & 0.193 & 0.194 & 0.996 & 1.026 & 0.197 & 0.199 \\
 &  & $K=1$ & 1.497 & 1.499 & 0.075 & 0.075 & 0.998 & 1.009 & 0.124 & 0.124 \\
 &  & $K=5$ & 1.500 & 1.502 & 0.074 & 0.074 & 1.000 & 1.012 & 0.124 & 0.124 \\
 &  & Folded & 1.500 & 1.502 & 0.074 & 0.074 & 1.000 & 1.012 & 0.124 & 0.124 \\
\bottomrule
\end{tabular}
\end{table}

\subsection{Summary of the evidence}

The simulations support three statements. The asymptotic bias of a Whittle estimator
that ignores or truncates aliasing is governed by the misspecification ratio
$\delta_K$, whose supremum is given exactly by Proposition~\ref{prop:delta}(a) for
the naive candidate and is bounded by \eqref{eq:deltaK} for truncated candidates.
That supremum is determined almost entirely by the tail exponent and is insensitive
to the sampling interval, as Corollary~\ref{cor:D} predicts, so that finer sampling
does not by itself cure the naive estimator. Finally, the two remedies have different
costs: retaining $K$ translates, with $K$ chosen from the tail exponent, removes the
bias with no loss of efficiency, whereas restricting the band removes it at a cost in
variance that is modest when the smoothness is known and substantial when it is
estimated.

\FloatBarrier
\section{Limitations and conclusion}\label{sec:conclusion}

The results of this paper are of three kinds, and their standing differs. The
monotonicity theorem, the identities that follow from it, and the truncation bounds
are exact statements at a fixed sampling interval, proved under a convex or monotone
tail. The statements about Whittle estimation are of a more limited kind:
Propositions~\ref{prop:score} and~\ref{prop:delta} characterize and bound the score of
a misspecified contrast at the true parameter, and the passage from the score to the
asymptotic bias rests on the first-order approximation \eqref{eq:firstorder}, which is
accurate when the misspecification ratio is small and is not a bound. The numerical
evidence of Section~\ref{sec:mc} indicates that the asymptotic bias is close to
proportional to the supremum of the misspecification ratio, but this is an
observation for the Mat\'ern family and not a theorem.

Several limitations should be noted. First, the analysis is confined to scalar
processes observed at equally spaced times. The quantity evaluated in
Corollary~\ref{cor:stein} was introduced by Stein (1999) for random fields on a
lattice in any dimension, and the extension of the monotonicity argument to that
setting, where the translates are indexed by a lattice and the band is a cube, is not
attempted here. Second, the convexity condition excludes spectral densities with a
peak above the Nyquist frequency. For such processes the location of the largest
aliasing error depends on the position of the peak, and only the uniform bound of
Proposition~\ref{prop:uniform} is available. Third, the bound \eqref{eq:deltaK} for
truncated contrasts is conservative by a factor of about two in the cases examined.
The misspecification ratio $\delta_K$ was found numerically to be increasing across
the band for $K\ge1$, which would give its supremum exactly, but this has not been
proved. Fourth, the simulations cover Gaussian Mat\'ern processes with three values
of the smoothness parameter, one sample size, and a tapered periodogram; they do not
include a comparison with the debiased Whittle likelihood of Sykulski et al. (2019),
which corrects for aliasing and for finite-sample leakage together.

Within these limits, the paper supplies explicit answers to the questions posed in
the Introduction. For a spectral density that is convex beyond the Nyquist frequency,
the aliasing error increases with absolute frequency across the band; its largest
value on any sub-band is its value at the upper edge, and at the Nyquist frequency it
is a half-integer lattice sum less one term. The error from retaining finitely many
translates has the same structure and is bounded explicitly under a power-law
envelope. For Whittle estimation of continuous-time models, the relative size of the
neglected translates is determined, to a close approximation, by the tail exponent of
the spectral density and not by the sampling interval, so that the number of
translates needed for a given accuracy can be fixed in advance from the smoothness of
the model.

\section*{Data availability statement}

No empirical data are used. The simulation results can be reproduced with the code
provided as supplementary material.

\section*{References}

\noindent Brockwell, P. J., Ferrazzano, V. and Kl\"uppelberg, C. (2012). High
frequency sampling of a continuous-time ARMA process. \emph{Journal of Time Series
Analysis} 33(1), 152--160.

\medskip\noindent Brockwell, P. J., Ferrazzano, V. and Kl\"uppelberg, C. (2013).
High-frequency sampling and kernel estimation for continuous-time moving average
processes. \emph{Journal of Time Series Analysis} 34(3), 385--404.

\medskip\noindent Brown, J. L., Jr. (1978). On mean-square aliasing error in the
cardinal series expansion of random processes. \emph{IEEE Transactions on Information
Theory} 24(2), 254--256.

\medskip\noindent Dahlhaus, R. and Wefelmeyer, W. (1996). Asymptotically optimal
estimation in misspecified time series models. \emph{Annals of Statistics} 24(3),
952--974.

\medskip\noindent Guillaumin, A. P., Sykulski, A. M., Olhede, S. C. and Simons, F. J.
(2022). The debiased spatial Whittle likelihood. \emph{Journal of the Royal
Statistical Society, Series B} 84(4), 1526--1557.

\medskip\noindent Guinness, J. (2022). Inverses of Mat\'ern covariances on grids.
\emph{Biometrika} 109(2), 535--541.

\medskip\noindent Hansen, L. P. and Sargent, T. J. (1983). The dimensionality of the
aliasing problem in models with rational spectral densities. \emph{Econometrica}
51(2), 377--387.

\medskip\noindent Phillips, P. C. B. (1973). The problem of identification in finite
parameter continuous time models. \emph{Journal of Econometrics} 1(4), 351--362.

\medskip\noindent Stein, M. L. (1999). \emph{Interpolation of Spatial Data: Some
Theory for Kriging}. Springer, New York.

\medskip\noindent Sykulski, A. M., Olhede, S. C., Guillaumin, A. P., Lilly, J. M. and
Early, J. J. (2019). The debiased Whittle likelihood. \emph{Biometrika} 106(2),
251--266.

\end{document}